\documentclass[compsoc,journal]{IEEEtran}
\usepackage[T1]{fontenc}
\usepackage{amsmath,amsfonts,amssymb}
\usepackage{amsthm}
\usepackage{algorithm}
\usepackage{algpseudocode}
\usepackage{array}
\usepackage[caption=false,font=footnotesize]{subfig}
\usepackage{textcomp}
\usepackage{stfloats}
\usepackage{url}
\usepackage{verbatim}
\usepackage{graphicx}
\usepackage{cite}
\usepackage{booktabs}
\usepackage{multirow}
\usepackage{siunitx}
\usepackage{tabularx}
\usepackage{xcolor}
\usepackage{xspace}
\usepackage{tikz}
\usepackage{pifont}
\usepackage[hidelinks]{hyperref}
\graphicspath{{figure/}}
\newcolumntype{L}[1]{>{\raggedright\arraybackslash}p{#1}}
\newcolumntype{P}[1]{>{\raggedright\arraybackslash}p{#1}}

\newcommand{\sysname}{\textsc{WiFetch}\xspace}
\newcommand{\E}{\mathbb{E}}

\newcommand{\N}{\mathcal{N}}

\newcommand{\V}{\mathcal{V}}
\newcommand{\X}{\mathcal{X}}
\newcommand{\ind}[1]{\mathbf{1}\!\left\{#1\right\}}

\newcommand{\DCA}{\mathrm{DCA}}

\newcommand{\stFREE}{\textsf{FREE}}
\newcommand{\stRES}{\textsf{RESERVED}}
\newcommand{\stWR}{\textsf{WRITING}}
\newcommand{\stCOM}{\textsf{COMMITTED}}
\newcommand{\stCON}{\textsf{CONSUMED}}
\newcommand{\stCAN}{\textsf{CANCELLED}}
\newcommand{\stDRN}{\textsf{DRAINING}}
\newcommand{\stQUA}{\textsf{QUARANTINED}}
\theoremstyle{plain}
\newtheorem{theorem}{Theorem}

\newtheorem{proposition}{Proposition}
\newtheorem{corollary}{Corollary}
\theoremstyle{definition}

\algrenewcommand\algorithmicensure{\textbf{Output:}}

\begin{document}
\bstctlcite{IEEEtranBSTCTL_NoDash}
\raggedbottom 

\title{WiFetch: Progressive Wireless Data Access for Interactive AI}

\author{Zongxi~Liu, Hongyang~Du$^*$, Kaibin Huang,~\IEEEmembership{Fellow,~IEEE,} and Dong In Kim,~\IEEEmembership{Life Fellow,~IEEE,}
   \thanks{Zongxi Liu, Hongyang Du and Kaibin Huang are with the Department of Electrical and Computer Engineering, The University of Hong Kong, Hong Kong SAR, China (e-mail: lzxixi@connect.hku.hk; huangkb@hku.hk; duhy@hku.hk).}
   \thanks{Dong In Kim is with the Department of Electrical and Computer Engineering, Sungkyunkwan University, Korea (e-mail: dongin@skku.edu).}
   }

\maketitle

\vspace{-1cm}
\begin{abstract}
   As artificial intelligence (AI) models become more capable, interactive AI is emerging as a way to deliver services at the wireless edge. To respond promptly when observations from mobile devices arrive at different times, the edge server can use progressive inference to process early inputs while later ones are still in transit. However, wireless schedulers that prioritize transfers by data size and link rate cannot determine which additional inputs a task needs, when they must arrive to leave time for inference, or when the server should answer with the inputs at hand. Drawing on the write operation in remote direct memory access, we propose \sysname, a progressive wireless data access framework that lets the server select and authorize individual transfers as tasks progress. To decide whether to fetch complementary inputs and when to deliver them, \sysname weighs their expected contribution to a timely correct answer against their airtime and memory costs, accounting for the computation that remains before the deadline. In end-to-end simulations, \sysname achieves higher mean weighted utility of timely correct answers than the evaluated baselines at every tested load under both memory budgets. We further implement a receiver-authorized protocol for existing network stacks to deploy \sysname on an edge server for multi-view question answering. In live inference experiments, \sysname achieves 2.7\% higher mean weighted utility than the best-performing baseline on a controlled uplink. On a three-device Wi-Fi testbed, it achieves 4.5\% higher mean weighted utility with 24.7\% less image payload than the same baseline. The code is available at \url{https://github.com/NICE-HKU/WiFetch/}.
\end{abstract}

\begin{IEEEkeywords}
   Interactive edge artificial intelligence, progressive inference, task-aware scheduling, wireless data access.
\end{IEEEkeywords}

\IEEEpeerreviewmaketitle

\section{Introduction}
\label{sec:intro}

\IEEEPARstart{A}{s} artificial intelligence (AI) models gain the ability to interpret events as they unfold~\cite{chen2024videollmonline}, interactive AI services can help users make decisions while there is still time to act. At the wireless edge, a user can request assistance and an edge server can combine observations from several mobile devices to answer the request or guide an action~\cite{shao2023multidevice,lin2025bev}. For example, in aerial monitoring, an operator can ask about conditions on the ground, and the server can draw on images from drones observing the area from different angles~\cite{zha2026aircopbench}.

In such services, observations for the same request can arrive at different times over separate wireless links. If the server waits for every input before starting inference, the first observations sit idle while the devices transmit the rest. To make use of this time, we consider \emph{progressive inference}, in which the model processes the inputs already available and extends that computation as further inputs arrive~\cite{lan2023progressive}. Processing at the server can then overlap with transmission from the devices.

\begin{figure}[t]
   \centering
   \includegraphics[width=\columnwidth]{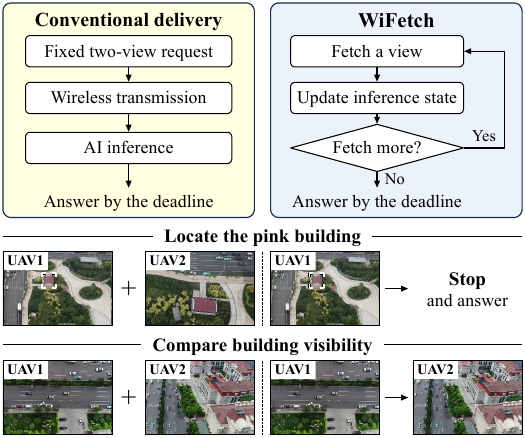}
   \caption{Conventional data delivery and progressive data access with \sysname. In the AirCopBench examples~\cite{zha2026aircopbench}, the model locates the building with UAV1's view alone and needs both views to compare building visibility.}
   \label{fig:cases}
\end{figure}

However, deploying progressive inference at the wireless edge poses three problems for conventional wireless schedulers that choose among pending transmissions using channel conditions or packet deadlines~\cite{liu2001opportunistic,hou2009qos}. First, ranking transfers by size and link rate overlooks how the value of one view depends on the others available to the same task. In the building-visibility comparison in Fig.~\ref{fig:cases}, the model answers incorrectly with either view alone and correctly with both. Serving the shortest uploads from several such tasks can therefore leave each comparison one view short. Second, the deadline for an answer does not specify when each view must arrive. In the same comparison, receiving the first view early lets the server's graphics processing unit (GPU) process it while the second is in transit. The second view must still arrive early enough for the GPU to process it and generate the answer. Third, a pending transfer may no longer justify its airtime as inference proceeds. In the localization example in Fig.~\ref{fig:cases}, the model correctly locates the pink building relative to the curved path using UAV1's view alone. When another view offers little expected improvement, the server can answer from the view at hand and give the airtime to a comparison task still waiting for its second view.

These decisions require a wireless access mechanism that lets the edge server authorize individual transfers and determine when each input is ready for inference. To support such control, we draw on remote direct memory access (RDMA), which lets a sender write to a designated region of remote memory. The write identifies the destination for an input, and the receiver can make that input available for processing once the write completes and the data are visible to the processor~\cite{rfc5040,nvidia_gpudirect}. Giving the edge server similar control over individual inputs would let it decide which data to acquire next after observing the progress of ongoing tasks. We therefore propose treating wireless data access as a progressive decision process in which the server revisits what to fetch, when to deliver it, and when to answer with the data at hand.

To realize this principle, we propose \sysname, a progressive wireless data access framework for interactive edge AI. Across concurrent tasks, \sysname weighs the expected gain in timely answer accuracy from a group of inputs against the airtime needed to acquire them and the memory occupied while the task waits. As shown in Fig.~\ref{fig:cases}, each completed input becomes available to the model, and the server uses the remaining work and time to deadline to grant further transfers or start the answer.

Our contributions are as follows.
\begin{itemize}
   \item \emph{Analysis.} We show why request-level information alone is insufficient for scheduling progressive inference. Our analysis establishes the need to account for dependencies among inputs, derives delivery deadlines from the computation that remains at each stage, and characterizes when the expected inference gain justifies the resource cost of further acquisition.

   \item \emph{Algorithm.} We propose \sysname, which evaluates complementary inputs jointly and schedules their delivery according to stage deadlines. By revising its grants as inference proceeds, \sysname coordinates access to shared airtime and memory and lets each task stop fetching inputs when it can make better use of the remaining time by answering.

   \item \emph{Evaluation and deployment.} In end-to-end simulations, \sysname achieves higher mean weighted utility of timely correct answers than the evaluated baselines at every tested load under both memory budgets. We also design and implement a receiver-authorized protocol that supports progressive data access on existing network stacks. We deploy the protocol on a controlled uplink and on a three-device Wi-Fi testbed with live inference. On the Wi-Fi testbed, \sysname improves mean weighted utility by 4.5\% over the best-performing baseline while reducing the received image payload by 24.7\%.
\end{itemize}

Sections~\ref{sec:related} and~\ref{sec:model} review related work and formulate the scheduling problem, respectively, and Sections~\ref{sec:solution}--\ref{sec:conclusion} present the design, evaluation, and conclusions.

\section{Related Work}
\label{sec:related}

\subsection{Progressive Data Acquisition for Edge Inference}
\label{sec:related-acquisition}
Task-oriented communication uses the inference objective to guide what devices transmit~\cite{cai2025query}. Shao et al.\ train distributed feature encoders to retain information useful for joint inference at the edge~\cite{shao2023multidevice}. In cooperative perception, Where2comm uses spatial confidence maps to select the regions that agents share~\cite{hu2022where2comm}. When inputs arrive progressively, the server can also use what it has already received to guide further transmission. Lan et al.\ weigh the expected reduction in classification uncertainty from additional features against their transmission cost to decide when to stop~\cite{lan2023progressive}. Du et al.\ run inference on a low-quality video stream and ask the camera to resend selected regions at higher quality~\cite{du2020dds}. These methods adapt data acquisition to the needs of an individual inference task. How to coordinate progressive acquisition across tasks that share wireless resources remains an open question in this line of work.

\subsection{Scheduling for Timely Edge Inference}
\label{sec:related-wireless}
Wireless schedulers use channel conditions to allocate service among users~\cite{liu2001opportunistic,jalali2000hdr}. Timely-throughput models credit packets delivered before a deadline~\cite{hou2009qos}, while age-of-information models track the freshness of received updates~\cite{kaul2012aoi}. Scheduling at the application level also accounts for the work that transfers serve. In datacenter networks, STORM uses remaining request size and queue-pair backlog to prioritize RDMA requests~\cite{wu2026storm}, and coflow schedulers coordinate related flows to reduce the time until an entire group completes~\cite{chowdhury2012coflow,chowdhury2014varys}. For remote inference, Shisher et al.\ jointly schedule feature generation and wireless transmission across concurrent tasks, relating feature freshness to inference error~\cite{shisher2025coscheduling}. These formulations account for deadlines, dependencies, or the time spent producing inputs. They leave open how the timing of input delivery should depend on the progress of inference at the receiver.

\subsection{Remote Data Access and Edge Inference Serving}
\label{sec:related-gpu}
RDMA lets a sender write data to a registered memory region on a remote host~\cite{ibta_rocev2,rfc5040,rfc5041}. GPUDirect RDMA extends remote access to GPU memory, subject to ordering and visibility requirements for GPU execution~\cite{nvidia_gpudirect}. Wireless-RDMA examines the feasibility of RDMA over wireless links and its potential to reduce overhead on the host central processing unit (CPU)~\cite{li2022wrdma}. WiCi provides wireless access to a nearby GPU by offloading GPU operations from mobile devices over Wi-Fi~\cite{shen2026wici}.

At the server, inference systems manage the execution time and memory of concurrent requests~\cite{wang2024swapnet}. Clockwork exploits predictable GPU execution times to meet request-level latency targets~\cite{gujarati2020clockwork}. vLLM manages memory for the key-value cache~\cite{kwon2023vllm}, and Sarathi-Serve schedules input processing in chunks alongside ongoing generation~\cite{agrawal2024sarathi}. Wireless access and inference serving have largely been studied separately, leaving limited support for wireless data access that adapts as inference proceeds.

\section{System Model and Problem Formulation}
\label{sec:model}

In this section, we model the wireless uplink, receiver memory, and multi-view inference tasks, and then formulate the scheduling problem.

\begin{figure*}[t]
   \centering
   \includegraphics[width=\textwidth]{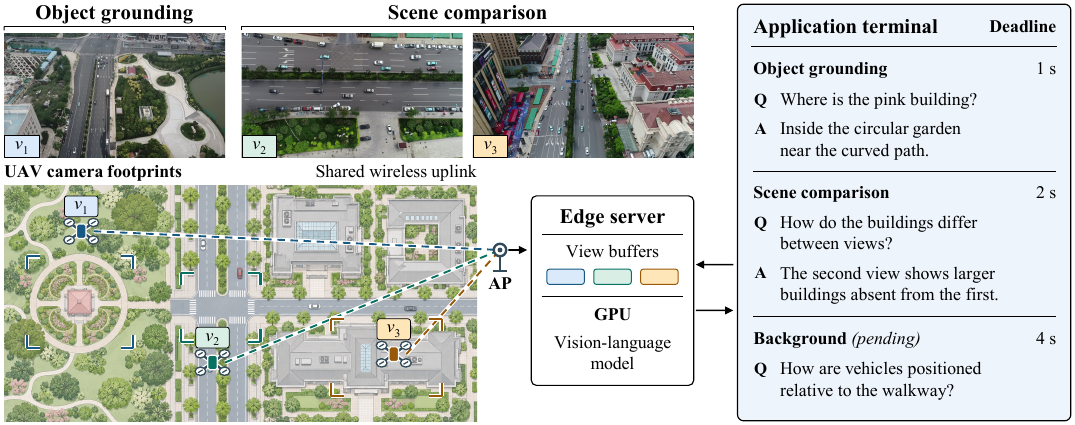}
   \caption{System model for multi-view question answering over a shared wireless uplink.}
   \label{fig:scene}
\end{figure*}

As shown in Fig.~\ref{fig:scene}, an edge server equipped with a GPU receives camera views from $N$ mobile sources indexed by $\N=\{1,\dots,N\}$. The access point (AP) that grants uplink airtime is co-located with or tightly coupled to the server. Each visual question answering task poses a question about a scene. Each view reaches the server through a remote write to an authorized buffer. The vision-language model (VLM) can encode a view as soon as its write commits and answer the question using a subset of the views.

\subsection{Wireless Uplink Model}
\label{sec:model-setting}

At time $t$, source $i\in\N$ has channel state $X_i(t)$ in a finite state space $\X$. These states evolve as Markov chains independently across sources and independently of the data and scheduling decisions. Let $\rho_i(x)$ denote the effective delivery rate in bytes per second when source $i$ has the full channel in state $x\in\X$, with $\rho_i(x)=0$ during an outage. Its rate at time $t$ is $\rho_i(t)=\rho_i(X_i(t))$.

The AP allocates uplink airtime through transmission grants~\cite{ieee80211ax,3gpp38300,nikaein2014oai,gomez2016srslte}. For a write $w$ from source $i_w$, let $a_w(t)$ denote its share of the available airtime at time $t$. The resulting service rate is $a_w(t)\rho_{i_w}(t)$.

Let $L_w$ be the size of write $w$ in bytes and $\ell_w(t)$ its remaining bytes at time $t$. The remaining byte count starts at $L_w$ and falls at the write's service rate until it reaches zero. Its remaining airtime $A_w(t)$ is the time needed to deliver those bytes if it receives the full channel from $t$ onward~\cite{liu2026wisi}. Writing $s$ for elapsed time and $r$ for integration time,
\begin{equation}
   A_w(t)=\inf\left\{s\ge0 \,\middle|\,
   \int_t^{t+s}\rho_{i_w}(r)\,dr\ge\ell_w(t)\right\}.
   \label{eq:remaining-airtime}
\end{equation}
Its distribution depends on the current channel state $X_{i_w}(t)$. For a constant positive rate, $A_w(t)=\ell_w(t)/\rho_{i_w}(t)$.

\subsection{Receiver Memory Model}
\label{sec:model-write}

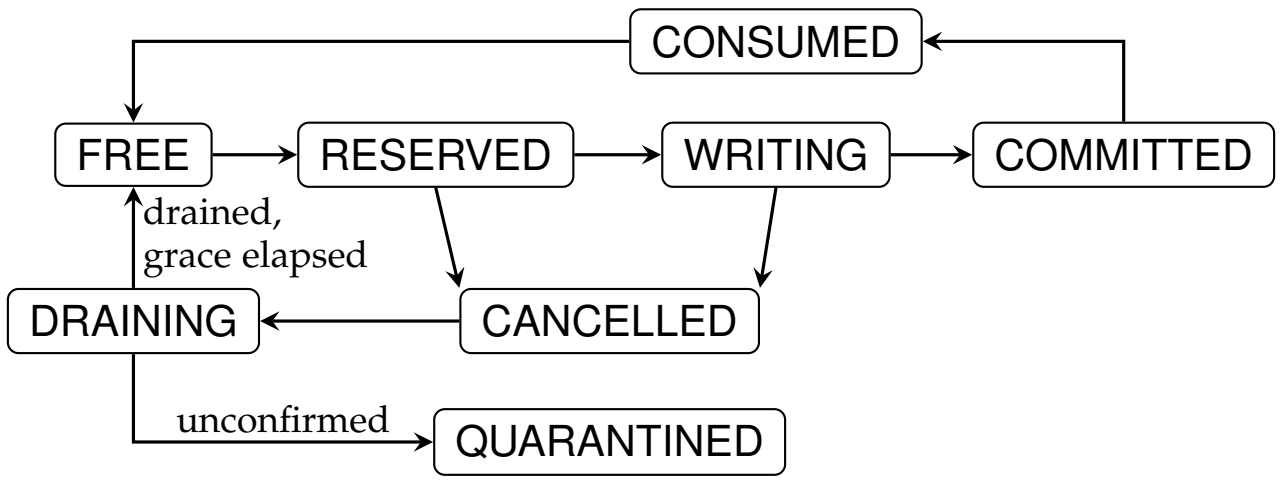
\begin{figure}[t]
   \centering
   \begin{tikzpicture}[
         state/.style={draw,rounded corners=2pt,inner xsep=4pt,inner ysep=3pt,font=\footnotesize},
         transition/.style={->,>=stealth,semithick},
         condition/.style={font=\scriptsize,inner sep=1.5pt}]
      \node[state] (free) at (0,0) {\stFREE};
      \node[state] (res) at (2.0,0) {\stRES};
      \node[state] (wr) at (4.25,0) {\stWR};
      \node[state] (com) at (6.55,0) {\stCOM};
      \node[state] (con) at (4.25,0.75) {\stCON};
      \node[state] (can) at (3.15,-1.10) {\stCAN};
      \node[state] (drn) at (0,-1.10) {\stDRN};
      \node[state] (qua) at (3.15,-1.90) {\stQUA};
      \draw[transition] (free) -- (res);
      \draw[transition] (res) -- (wr);
      \draw[transition] (wr) -- (com);
      \draw[transition] (com.north) |- (con.east);
      \draw[transition] (con.west) -| (free.north);
      \draw[transition] (res.south) -- (can.north west);
      \draw[transition] (wr.south) -- (can.north east);
      \draw[transition] (can.west) -- (drn.east);
      \draw[transition] (drn.north) -- node[condition,right,align=left] {drained,\\grace elapsed} (free.south);
      \draw[transition] (drn.south) |- node[condition,pos=0.75,above] {unconfirmed} (qua.west);
   \end{tikzpicture}
   \caption{Lifecycle of a receive slot.}
   \label{fig:slot}
\end{figure}

Drawing on RDMA memory registration and access control, we assume that the server pre-registers a pool of GPU or pinned host memory and divides it into slots. As shown in Fig.~\ref{fig:slot}, when the server admits a write, it reserves a slot for the view and authorizes the source to write to that slot~\cite{rfc5040}. The write commits once the complete view is visible to the GPU~\cite{nvidia_gpudirect}, and the slot is released when the GPU finishes processing the view. If the server revokes a write, it can reuse the slot once outstanding placements have drained and the grace period has elapsed. A slot whose writes cannot be confirmed to have drained remains in quarantine.

A write $w$ from source $i_w$ for task $k_w$ has descriptor
\begin{equation}
   w=\langle k_w,i_w,\mathrm{mr}_w,o_w,L_w,\kappa_w,\nu_w\rangle ,
   \label{eq:write-descriptor}
\end{equation}
where $\kappa_w$ authorizes the source to write $L_w$ bytes at offset $o_w$ in region $\mathrm{mr}_w$ for slot version $\nu_w$. The write commits at time $\tau_w$ when the server has verified that all $L_w$ bytes of the current version are in place and visible to the GPU.

A task uses memory for its writes, committed views, model state, and workspace. Its total occupancy at $t$ is
\begin{equation}
   \begin{aligned}
      M_k(t)={} & M^{\mathrm{res}}_k(t)+M^{\mathrm{fly}}_k(t)+M^{\mathrm{raw}}_k(t) \\
                & +M^{\mathrm{st}}_k(t)+M^{\mathrm{ws}}_k(t),
   \end{aligned}
   \label{eq:mem}
\end{equation}
where $M^{\mathrm{res}}_k$ and $M^{\mathrm{fly}}_k$ account for reserved writes and for writes in flight, draining, or quarantined, respectively. $M^{\mathrm{raw}}_k$ holds committed views until their GPU stages finish. The server retains the model state $M^{\mathrm{st}}_k$ and the workspace $M^{\mathrm{ws}}_k$ until the task answers.

\subsection{Multi-View Inference Tasks}
\label{sec:model-task}

Task $k$ arrives at time $\alpha_k$ and has absolute deadline $D_k$. Its candidate set $\V_k$ contains $m_k=|\V_k|$ views from distinct sources. Each view belongs to one task and is identified by its write. At arrival, the application supplies the scheduler with task metadata $Z_k$ that distinguish required views from optional views and specify the task type, a representation of the question, and each view's source, pose, and size.

For fixed task metadata $Z_k$, we model the probability of a correct VLM answer as a function $u_k(S)$ of the committed view set $S\subseteq\V_k$.
As a special case, suppose the VLM answers correctly with probability $\bar u_k\in[0,1]$ whenever $S$ contains all views in a required set $\V_k^{\mathrm{req}}\subseteq\V_k$, and with probability zero otherwise.
Then $u_k(S)=\bar u_k\ind{\V_k^{\mathrm{req}}\subseteq S}$, where $\ind{E}$ denotes the indicator of event $E$.

Each task has an independent GPU pipeline that processes its views in commit order. A stage starts as soon as its input is ready and the preceding stage is complete. Let $g_{k,j}\ge0$ be the GPU time for the $j$th view in that order, and $h_k(S)\ge0$ the time needed to produce an answer after processing the views in $S$. We model $h_k(S)$ as nondecreasing with set inclusion.

\subsection{Problem Formulation}
\label{sec:model-obj}

Let $\pi$ denote the scheduling policy. At time $t$, it chooses which writes to reserve or revoke and how much airtime to grant each write. For each task $k$, it also decides when to stop fetching views and which processed views $S_k\subseteq\V_k$ to use for the answer. Denote these actions by $\mathbf d(t)$. A task earns a unit reward for a correct answer delivered by its deadline. Its reward is $R_k=\ind{T_k\le D_k}\ind{\hat y_k=y_k}$, where $T_k$ is the answer completion time, $\hat y_k$ is the answer produced, and $y_k$ is the ground truth. A task that does not answer has $T_k=+\infty$ and $R_k=0$.

We formulate the scheduling problem as P1, which maximizes the long-run average weighted reward subject to airtime, memory, remote-write, and GPU timing constraints.
\begin{subequations}
   \label{eq:p1}
   \begin{align}
      \max_{\pi}\quad
       & \lim_{K\to\infty}\frac{1}{K}\sum_{k=1}^K \E[w_k R_k]
      \label{eq:p1-objective}                                      \\
      \text{s.t.}\quad
       & a_w(t)\ge0\quad\forall w,t,\notag                         \\
       & \sum_w a_w(t)\le1\quad\forall t,
      \label{eq:airtime}                                           \\
       & \sum_k M_k(t^+)\le\bar M\quad\forall t,
      \label{eq:memory-capacity}                                   \\
       & (q_w(t^-),q_w(t))\in\mathcal T_w(t),\notag                \\
       & a_w(t)>0\implies q_w(t)\in\{\stRES,\stWR\},\notag         \\
       & \ell_w(\tau_w)=0\quad\text{if }w\text{ commits},
      \label{eq:write-constraints}                                 \\
       & b_{k,j}=\max\{\tau_{w_{k,j}},f_{k,j-1}\},\notag           \\
       & f_{k,j}=b_{k,j}+g_{k,j},\notag                            \\
       & S_k\subseteq\{w_{k,j}\mid f_{k,j}\le T_k-h_k(S_k)\}
      \notag                                                       \\[-1pt]
       & \hspace{1em}\text{if }T_k<+\infty,
      \label{eq:compute-constraints}                               \\
       & \mathbf d(t)=\pi_t(\mathcal H_t^{\mathrm{obs}},U_{\le t})
      \quad\forall t .
      \label{eq:policy-information}
   \end{align}
\end{subequations}
where $w_k\ge0$ is the task weight supplied at arrival as part of $Z_k$.

Constraint~\eqref{eq:airtime} bounds the total airtime share. Constraint~\eqref{eq:memory-capacity} compares the memory occupied immediately after the decisions at $t$, including new reservations, with the pool capacity $\bar M$. In~\eqref{eq:write-constraints}, $\mathcal T_w(t)$ allows the slot to retain its state or follow a transition in Fig.~\ref{fig:slot}, with $q_w(t^-)$ and $q_w(t)$ denoting its states before and after the decision. Only reserved or active writes can receive airtime, and a write commits only on completion.

In~\eqref{eq:compute-constraints}, $b_{k,j}$ and $f_{k,j}$ are the GPU start and finish times for the $j$th committed write $w_{k,j}$, with $f_{k,0}=\alpha_k$. Each view used for an answer must finish processing by the time answer generation starts. In~\eqref{eq:policy-information}, the decision rule $\pi_t$ uses the history $\mathcal H_t^{\mathrm{obs}}$ of task metadata, channel observations, protocol and GPU events, and committed view contents, together with the policy's random draws $U_{\le t}$ available by $t$.

P1 is computationally intractable. Consider single-view tasks that arrive together on a constant-rate uplink, with sufficient receiver memory and an immediate correct answer upon delivery. Each view then corresponds to a job on a single machine, with processing time equal to its airtime and a penalty equal to its task weight for late delivery. If the same batch recurs after all deadlines have passed, maximizing long-run reward amounts to minimizing the total weight of tardy jobs in each batch. This single-machine scheduling problem is NP-hard~\cite{karp1972}, and hence so is P1.

We measure performance over all arriving tasks. The \emph{deadline-constrained accuracy} (DCA) is the fraction answered correctly by their deadlines,
\begin{equation}
   \DCA(\pi)=\lim_{K\to\infty}\frac{1}{K}\sum_{k=1}^K\E[R_k].
\end{equation}
The \emph{weighted timely-correct utility} (WTU) weights each such answer by its task priority,
\begin{equation}
   \mathrm{WTU}(\pi)=\lim_{K\to\infty}\frac{1}{K}\sum_{k=1}^K\E[w_k R_k].
\end{equation}
P1 maximizes WTU, which reduces to DCA when all tasks have unit weight.

\section{WiFetch: Analysis and Algorithm Design}
\label{sec:solution}

To address P1 online, we consider whether task $k$, with committed views $S=\mathcal C_k(t)$ at $t$, should fetch an additional set of views $B$. This decision depends on how much $B$ improves answer accuracy given $S$, when its views must reach the GPU to realize that gain, and how much airtime and receiver memory the transfer requires. We examine these three aspects in turn.

\subsection{Link Rates and Task Membership}
\label{sec:sol-insuff}
When several sources have views ready to transmit, the scheduler must decide which write should receive the next uplink grant. A natural starting point is to adapt the request priorities used by STORM~\cite{wu2026storm} and rank pending writes by their remaining size and source backlog. On a wireless uplink, however, two writes of the same size can require different amounts of airtime because their sources transmit at different rates. Even when these rates are known, the value of completing a write can depend on which other views its task needs to answer.

\begin{proposition}[Byte priorities under heterogeneous rates]\label{prop:byte-priority}
  Suppose all tasks arrive together with one required write each, a common deadline, and zero GPU and answer times. Let $\phi(\ell,q)$ rank a write by its remaining bytes $\ell$ and the number $q$ of pending writes at its source. At fixed $q$, shorter writes have at least as much priority as longer ones, and writes tied for highest priority share airtime equally. For every such priority rule and every integer $K\ge1$, there is an instance with $K+1$ tasks and constant link rates on which the rule completes no task by the deadline and the optimum completes $K$.
\end{proposition}

{\noindent\textbf{Proof.} Give each source one write, with zero GPU work and common deadline $D=KL$. Each of $K$ fast sources holds $L$ bytes at unit rate. One slow source holds $s<L$ bytes at rate below $s/D$. If $\phi$ is constant over positive byte counts at backlog one, sharing the channel leaves each fast write unfinished at $D$. Otherwise choose $s<L_0<L$ such that $\phi(s,1)>\phi(L_0,1)$. The slow write retains priority as its remaining byte count falls, so the fast writes cannot progress even to $L_0$. Serving the fast sources in sequence completes all $K$ on time. \hfill$\square$\par}
\par

\noindent\textbf{Discussion.} In Proposition~\ref{prop:byte-priority}, a shorter write on a slow link can occupy the uplink past the deadline while longer writes on fast links could all finish on time. Even for single-view tasks, the scheduler therefore needs the link rate to translate the remaining bytes into airtime. For multi-view tasks, we next examine whether knowing the airtime of every write suffices to schedule the views that a task needs together.

\begin{theorem}[Insufficiency of request-level information]\label{thm:insufficiency}
  Suppose the scheduler knows the source, size, arrival time, deadline, and future service rates of every write but cannot observe which writes belong to the same task. For every even task count $K$ and every $m\ge 2$, there are instances with $m$ required views per task and identical constant-rate links on which the optimum completes $K/2$ tasks. For any deterministic policy with this information, some such instance gives zero completions. For any randomized policy with the same information, some such instance gives at most $K2^{-m}$ completions in expectation.
\end{theorem}

{\noindent\textbf{Proof.} Let $N=Km$ equal-size writes arrive at zero on identical unit-rate links. Each write requires airtime $L$. Set the common deadline to $NL/2$ and the GPU and answer times to zero. Partition the writes into $K$ tasks of $m$ views each. A task completes when all its writes commit. At most $N/2$ writes fit by the deadline. Serving $K/2$ complete sets attains this limit.

A policy that cannot observe task membership has the same observations for every partition. For a deterministic policy, let $C$ be the set of writes it completes. Since $|C|\le N/2$ and $m\ge2$, at least $K$ writes lie outside $C$. Assign one such write to each task. The policy then completes no task.

For a randomized policy, choose the partition uniformly and independently of the policy. Conditional on its completed set $C$, each task is a uniform $m$-subset, with probability $\binom{|C|}{m}/\binom{N}{m}$ of completing. This probability is zero for $|C|<m$. Otherwise each factor $(|C|-j)/(N-j)$, $0\le j<m$, is at most $1/2$. Averaging gives at most $K2^{-m}$ expected completions, so some fixed partition achieves at most that expectation over the policy's randomness. \hfill$\square$\par}

\noindent\textbf{Discussion.} Theorem~\ref{thm:insufficiency} shows that even with exact knowledge of future service rates, a deterministic scheduler can fail to complete a single task if it cannot identify which writes belong to each task. Randomization achieves at most a fraction $2^{1-m}$ of the optimum in expectation in the worst case. The scheduler should therefore evaluate a group of writes by what their views add to the evidence already available for the same task. For task $k$ with committed views $S$, the potential gain from using all the views in $B$ is $\Delta u_k(B\mid S)=u_k(S\cup B)-u_k(S)$.

\vspace{-4pt}
\subsection{Stage Deadlines for Progressive Inference}
\label{sec:sol-staged}
To realize this gain, the GPU must process the selected views and generate task $k$'s answer by $D_k$. Fix a nonempty answer set $S_k$ and let $\tau_{k,(j)}$ be its $j$th commit time. Expanding~\eqref{eq:compute-constraints} gives the answer completion time
\begin{equation}
  F_k^{\rm prog}=h_k(S_k)+\max_{1\le j\le |S_k|}
  \left(\tau_{k,(j)}+\sum_{\ell=j}^{|S_k|}g_{k,\ell}\right).
  \label{eq:progressive-finish}
\end{equation}
Subtracting the answer time and the remaining GPU work from $D_k$ gives the latest commit time for position $j$,
\[
  \theta_{k,j}=D_k-h_k(S_k)-\sum_{\ell=j}^{|S_k|}g_{k,\ell}.
\]

These stage deadlines determine the transmission demand that tasks place on the shared uplink. Let $p_{k,[j]}$ denote the $j$th shortest airtime among the views in $S_k$, and let $n_k(t_2)$ count the stage deadlines of task $k$ at or before $t_2$. The interval demand condition is
\begin{equation}
  \sum_{k:\alpha_k\ge t_1}\ \sum_{j=1}^{n_k(t_2)}p_{k,[j]}
  \ \le\ t_2-t_1 \qquad \forall\, t_1\le t_2.
  \label{eq:demand}
\end{equation}

\begin{theorem}[Feasibility under stage deadlines]\label{thm:staged}
  Suppose each task has a fixed, admitted input set $S_k$ and an independent GPU pipeline with stage times determined by commit position. On a preemptible uplink with constant link rates, there exists a transmission schedule meeting all answer deadlines if and only if~\eqref{eq:demand} holds.
\end{theorem}

{\noindent\textbf{Proof.} By~\eqref{eq:progressive-finish}, $F_k^{\rm prog}\le D_k$ if and only if $\tau_{k,(j)}\le\theta_{k,j}$ for every $j$. A task released at or after $t_1$ must therefore commit at least $n_k(t_2)$ views by $t_2$. Even its $n_k(t_2)$ shortest writes require the airtime counted for it in~\eqref{eq:demand}. Summing over these tasks proves necessity.

For sufficiency, give the write with the $j$th shortest airtime in $S_k$ release time $\alpha_k$ and deadline $\theta_{k,j}$. The stage deadlines are nondecreasing in $j$, so the left-hand side of~\eqref{eq:demand} counts exactly the airtime due within each interval from writes released in that interval. By the preemptive EDF demand criterion~\cite{horn1974,baruah1990}, EDF meets all assigned deadlines. At least $j$ views then commit by $\theta_{k,j}$ for each $j$, which gives $F_k^{\rm prog}\le D_k$ for every task. \hfill$\square$\par}

Batch execution starts processing only after the last view arrives. Comparing its finish time with~\eqref{eq:progressive-finish} gives the latency saving for the same commit sequence.

\begin{corollary}[Latency saving under progressive execution]\label{cor:overlap}
  Fix a nonempty answer set $S_k$ of size $m$ and its commit sequence. If $F_k^{\rm batch}$ denotes the finish time, progressive execution saves
  \begin{equation}
    F_k^{\rm batch}-F_k^{\rm prog}
    =\min_{1\le j\le m}\!\left(\tau_{k,(m)}-\tau_{k,(j)}
    +\sum_{\ell<j}g_{k,\ell}\right).
    \label{eq:overlap-bound}
  \end{equation}
  The saving is at most $\sum_{\ell<m}g_{k,\ell}$. It reaches this bound when the GPU finishes all earlier stages by the last commit.
\end{corollary}

{\noindent\textbf{Proof.} The batch finish time is
\[
   F_k^{\rm batch}=\tau_{k,(m)}+\sum_{\ell=1}^{m}g_{k,\ell}+h_k(S_k).
\]
Subtracting~\eqref{eq:progressive-finish} gives~\eqref{eq:overlap-bound}. Each term in the minimum is nonnegative, and the term at $j=m$ gives the upper bound. If all earlier stages finish by $\tau_{k,(m)}$, only the last stage and answer generation remain at the last commit, so the saving equals $\sum_{\ell<m}g_{k,\ell}$. \hfill$\square$\par}
\par

\noindent\textbf{Discussion.} Corollary~\ref{cor:overlap} shows how early commits let GPU processing overlap with later transmissions. By Theorem~\ref{thm:staged}, a task needs at least $j$ commits by its $j$th stage deadline. Among all groups of $j$ writes, those with the shortest airtimes place the least demand on the uplink before that deadline. We therefore use \emph{staged earliest-deadline-first with shortest-airtime-first assignment} (SEDF-SAF) to schedule an admitted set of writes. Within each task, the scheduler assigns the write with the $j$th shortest airtime to the $j$th earliest stage deadline. Across tasks, it serves the write with the earliest assigned deadline. Under the assumptions of Theorem~\ref{thm:staged}, SEDF-SAF meets all answer deadlines whenever a feasible schedule exists for the admitted views.

\subsection{Resource Costs and the Stopping Condition}
\label{sec:sol-stoch}
Once task $k$ can answer on time using $S$, an additional view may improve its accuracy. Fetching that view occupies airtime and receiver memory that other tasks could use. To charge the task for these resources, we apply Lagrangian relaxation~\cite{adelman2008} to the shared airtime and memory constraints of P1, with prices $\lambda$ for airtime and $\mu$ for memory occupancy.

Consider $H$ slots of quantized service with independent GPU pipelines, known processing times, and a given utility for each usable subset. At fixed nonnegative prices $\lambda$ and $\mu$, task $k$ can choose its reservations, grants, and answer time to maximize its expected reward after airtime and memory charges. Denote this local value by
\begin{equation}
  \begin{aligned}
    V_k(\lambda,\mu)=\max_{\pi_k}\E\Bigg[ w_kR_k
                                     -\sum_t\bigg(&\lambda\sum_{w:k_w=k}a_w(t)\\[-2pt]
                                     &+\mu M_k(t)\bigg)\Bigg].
  \end{aligned}
  \label{eq:pertask}
\end{equation}
The inner sum is the task's share of slot $t$. Its policy must still satisfy the transport and inference constraints.

\begin{theorem}[Priced decomposition]\label{thm:lagrange}
  With exogenous Markov channels, relaxing the shared airtime and memory constraints at prices $\lambda$ and $\mu$ separates the finite-horizon problem into the task problems in~\eqref{eq:pertask}. Each admits a finite-horizon dynamic program. The optimal expected total reward $J_H^\star$ of the capacity-constrained problem satisfies
  \begin{equation}
    \begin{aligned}
      J_H^\star               & \le \mathcal L^\star=\min_{\lambda,\mu\ge0}\mathcal L(\lambda,\mu), \\
      \mathcal L(\lambda,\mu) & =\lambda H+\mu\bar M H+\sum_k V_k(\lambda,\mu).
    \end{aligned}
    \label{eq:dual-bound}
  \end{equation}
  The dual objective $\mathcal L$ is convex in $(\lambda,\mu)$. In the local problem, granting a write in the current slot is optimal if its advantage over idling, before the slot charge, is maximal among the writes and at least $\lambda$.
\end{theorem}

{\noindent\textbf{Proof.} A feasible policy uses at most $H$ units of airtime and $\bar M H$ units of memory-time. Add the nonnegative slack in each of these budgets, multiplied by its price, to the policy's expected reward. The result is $\lambda H+\mu\bar M H$ plus a sum of local priced returns. For each task, conditioning the joint policy's actions on its local state and channel observations gives a randomized local policy with the same state-action marginals under the relaxed capacities~\cite{hawkins2003,adelman2008}. Its return is at most $V_k$. This yields~\eqref{eq:dual-bound} for every price pair. Each $V_k$ is a maximum of affine functions of the prices, hence convex. For the grant rule, fix the slot's airtime action and optimize all other local actions and future decisions. The incremental value of granting a particular write over idling includes one slot charge $\lambda$. Maximizing the pre-charge advantage and comparing it with $\lambda$ gives the stated rule. \hfill$\square$\par}
\par

At these prices, task $k$ can compare answering from $S$ now with attempting one more view $v$ and then answering. Let $f_{k,S}$ denote the finish time of the GPU work on $S$, with $f_{k,S}+h_k(S)\le D_k$. By the stage timing in Section~\ref{sec:sol-staged}, the additional view can contribute only if
\begin{equation}
  \max\{f_{k,S},\tau_v\}+g_{k,|S|+1}+h_k(S\cup\{v\})\le D_k,
  \label{eq:contfeas}
\end{equation}
where $g_{k,|S|+1}$ is the GPU time for the additional view. Write $\theta_{k,v}=D_k-g_{k,|S|+1}-h_k(S\cup\{v\})$ for its latest useful commit time. Since $h_k(S)\le h_k(S\cup\{v\})$, waiting until $\theta_{k,v}$ still permits an answer from $S$ if $v$ misses its deadline.

Let $c_v$ be the expected cost of the attempt at prices $\lambda,\mu$, including its airtime and the additional memory held over time relative to answering from $S$. The attempt earns the accuracy gain from Section~\ref{sec:sol-insuff} only on timely delivery. Its expected net gain is
\begin{equation}
  \Gamma_v=w_k\,\E\!\left[\ind{\max\{f_{k,S},\tau_v\}\le\theta_{k,v}}\Delta u_k(\{v\}\mid S)\right]-c_v .
  \label{eq:one-step-gain}
\end{equation}
The attempt incurs $c_v$ even when the view misses its deadline, so the timely-delivery indicator applies only to the accuracy gain.

\begin{proposition}[Stopping with a timely fallback]\label{prop:ola}
  Suppose optional views are offered one at a time in fixed order, $S$ supports a timely answer, and utility is order-insensitive and nondecreasing with set inclusion. If a nonpositive one-step gain remains nonpositive at every reachable later decision state, stopping at the first nonpositive gain is optimal for the priced task.
\end{proposition}

\noindent\textbf{Proof.} A positive gain makes one attempt followed by stopping preferable to stopping now. At the last offer, stopping is optimal whenever the gain is nonpositive. At an earlier such state, all reachable successors also have nonpositive gain. If stopping is optimal there, continuing now yields only the one-step return, which cannot improve on stopping. Backward induction gives the rule~\cite{chow1971}. \hfill$\square$

\noindent\textbf{Discussion.} Once the one-step gain becomes nonpositive, Proposition~\ref{prop:ola} allows the task to answer immediately if every later opportunity also has nonpositive gain. Complementary views can violate this condition because fetching one view can increase the value of fetching the next. The scheduler must then compare the expected return from attempting the group $B$, after resource charges, with that from answering immediately using $S$.

\subsection{WiFetch Online Scheduling Algorithm}
\label{sec:sol-sched}
Sections~\ref{sec:sol-insuff}--\ref{sec:sol-stoch} establish how a task values a candidate group, when its views must commit, and what it costs. The exact single-task dynamic program tracks remaining bytes, commit order, GPU progress, and time to deadline. With $Q$ remaining-byte levels and a drain interval of at most $\Delta$ slots, each view has $Q+4+\Delta$ protocol states and $|\X|$ channel states. For a fixed horizon and bounded GPU times, the state count is $O\!\left(m_k![(Q+4+\Delta)|\X|]^{m_k}\right)$, where $m_k!$ accounts for commit order. Enumerating these states at each scheduling epoch becomes impractical as $m_k$ grows.

\begin{figure*}[t]
  \centering
  \includegraphics[width=\textwidth]{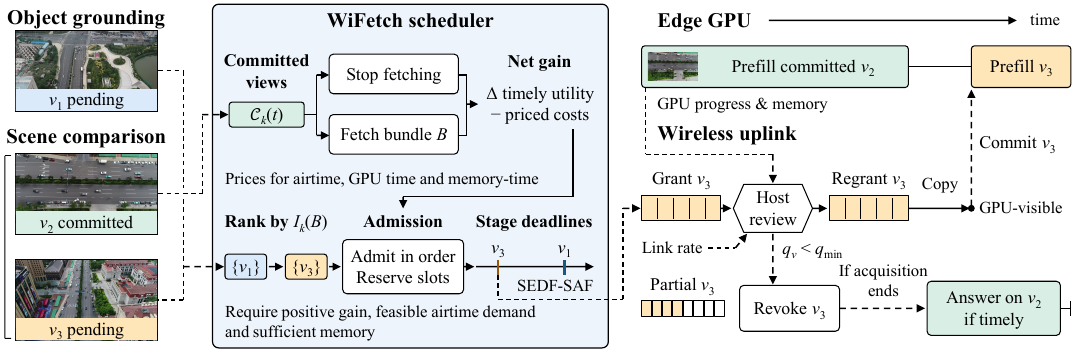}
  \caption{WiFetch scheduling algorithm.}
  \label{fig:arch}
\end{figure*}

As shown in Figure~\ref{fig:arch}, the \sysname scheduler operates in a multi-task environment. At the same scheduling epoch, several tasks can each have a group with positive expected net gain. Admitting all of them may require more airtime than is available before their stage deadlines or more receiver memory than the server can reserve. To make online decisions under these computational and resource constraints, we propose \sysname. The scheduler limits each candidate bundle to at most $b$ views and evaluates its return over a finite horizon. It ranks candidate groups by their expected gain per unit of airtime after memory and GPU charges, then tests each group alongside the outstanding writes before reserving its slots. SEDF-SAF determines which admitted write receives the next grant.

\textbf{Bundle selection and scoring.} Following Theorem~\ref{thm:insufficiency}, the scheduler evaluates each candidate bundle $B$ with $\mathcal C_k(t)$. Let $P_k$ contain the views available for selection and $O_k$ the admitted writes still outstanding. Known required inputs must fit in a bundle, and $b$ covers the largest required set.

For a bundle attempt, let $U_B$ be the committed views the task can use by its deadline and let $\hat u_k(U_B)$ estimate the probability of a correct answer, with value zero if no timely answer is possible. Let $u_k^{\rm now}$ be the estimated timely accuracy if acquisition ends now and the GPU finishes processing committed inputs. Extending the comparison in~\eqref{eq:one-step-gain} to a bundle gives the online score
\begin{equation}
  \begin{aligned}
    G_k(B)={} & w_k\bigl(\E[\hat u_k(U_B)]-u_k^{\rm now}\bigr)        \\
              & -\lambda\E[A_B]-\mu\E\!\int_t^\infty\Delta M_B(s)\,ds
    -\nu\E[\Delta G_B].
  \end{aligned}
  \label{eq:gain-bundle}
\end{equation}
Here $A_B$ is the airtime spent on the attempt, including expired writes. At time $s$, $\Delta M_B(s)$ is the memory occupied under continuation minus that under immediate termination of acquisition. Prices are expressed per unit of elapsed time. On a shared GPU, $\nu$ prices the additional processing time $\Delta G_B$; for independent pipelines $\nu=0$. Using $U_B$ credits partial delivery whenever a received subset supports an answer. The score approximates the continuation value for a group of views.

For each pending view, a channel dynamic program estimates its probability of committing by its stage deadline on an otherwise idle uplink. The scheduler uses these probabilities to estimate the return and resource costs over possible commit subsets. Let $\widetilde A_B$ denote the resulting expected airtime and $\lambda_B$ the effective airtime price for the stand-alone evaluation. A bundle containing an optional input is subject to an airtime price floor under overload. For a task with no required inputs and no views yet, its first view in shortest-airtime-first order pays the current price $\lambda$. The effective price is the total estimated airtime charge divided by $\widetilde A_B$. Let $\widetilde G_k(B)$ be the stand-alone gain in~\eqref{eq:gain-bundle} with this charge. For $\widetilde A_B>0$, the ranking index is
\begin{equation}
  I_k(B)=\frac{\widetilde G_k(B)+\lambda_B\widetilde A_B}{\widetilde A_B}.
  \label{eq:index}
\end{equation}
Adding back the airtime charge gives the expected improvement per unit of airtime after memory and GPU charges. Each task offers its highest-ranked bundle. With zero screening margin, a bundle must have positive stand-alone gain. With $\epsilon_f>0$, the scheduler also considers marginal bundles whose index reaches $(1-\epsilon_f)\lambda_B$.

\textbf{Admission under contention.} The full policy tests these offers in descending index order. Under the assumptions of Theorem~\ref{thm:staged}, condition~\eqref{eq:demand} tests whether the candidate and outstanding work can all finish on time. With uncertain airtimes, the scheduler uses an upper airtime quantile in this test. If the bundle passes and enough memory is available, the scheduler samples $R$ joint channel paths over $H$ slots. At the start of each simulated slot, the scheduler removes outstanding writes whose stage deadlines have passed, then serves the remaining writes in SEDF-SAF order. For each write $v$, $q_v$ is the fraction of sampled paths on which it commits before removal. The simulated commit times and GPU stages determine which views contribute to each task's answer by its deadline and hence its estimated gain from continuing. The scheduler reserves the candidate bundle if every such gain is nonnegative and $q_v\ge q_{\min}$ for every outstanding or proposed view.

\textbf{Continuation, revocation, and grants.} Algorithm~\ref{alg:sched} runs on task arrivals, channel, grant expiry, and transport or GPU completions. At each review, the scheduler revokes writes whose stage deadlines have passed. If a required view expires, the task ends acquisition. For the remaining writes, the scheduler estimates $q_v$, revokes those below threshold, and reevaluates the gain from the surviving writes. The tolerance $\epsilon_h$ allows an admitted task to continue through small fluctuations in expected gain. Ending acquisition revokes the remaining writes and starts an answer if the committed views still support one by the deadline.

The scheduler raises a resource price when estimated demand exceeds capacity over the relevant deadline window and lowers it as demand subsides. It projects each update onto nonnegative prices. The memory update includes both admitted allocations and candidate demand, so a full pool can still register excess demand.

\begin{algorithm}[t]
  \caption{One decision epoch of the full \sysname policy}\label{alg:sched}
  \small
  \begin{algorithmic}[1]
    \Require View sets $\mathcal C_k(t),P_k,O_k$, channel and GPU state, resource prices
    \State Revoke outstanding writes past their stage deadlines. End acquisition for a task if a required write expires.
    \State Release tasks with $O_k=\emptyset$ from the admitted set. End acquisition for those with $P_k=\emptyset$.
    \State Estimate $q_v$ and $G_k(O_k)$ jointly for outstanding work.
    \State Revoke views with $q_v<q_{\min}$. If revocation empties $O_k$, end acquisition for $k$. Reevaluate surviving writes after any revocation.
    \State End acquisition for each $k$ with $G_k(O_k)\le-\epsilon_h$.
    \State For each eligible task $k$, choose $B_k\subseteq P_k$ maximizing $I_k(B_k)$ over feasible bundle sizes.
    \For{each selected bundle in descending index order}
    \If{$I_k(B_k)<(1-\epsilon_f)\lambda_{B_k}\lor(\epsilon_f=0\land\widetilde G_k(B_k)\le0)$}
    \State End acquisition if the task holds views or memory. Otherwise leave it pending.
    \ElsIf{the outstanding writes and $B_k$ pass the demand test and memory is available for $B_k$}
    \State Estimate $G$ and $q$ jointly with $B_k$ included. If every affected task has nonnegative gain and every write has $q_v\ge q_{\min}$, reserve and admit $B_k$.
    \EndIf
    \EndFor
    \State Grant the next service quantum by SEDF-SAF and update the resource prices.
  \end{algorithmic}
\end{algorithm}

\subsection{Implementation}
\label{sec:implementation}
Section~\ref{sec:sol-sched} presents the \sysname online scheduling algorithm in detail. However, deploying \sysname on existing networks requires the receiver to enforce each grant, the executor to process views as they commit, and the scheduler to update its decisions promptly under contention. This section describes how we implement these operations.

\noindent\textbf{Receiver-Authorized Remote Writes.}
Datagrams carry image segments to the receiver, but datagram delivery alone neither authorizes a source to write to a particular slot nor tells the executor when the complete view is visible to the GPU. We therefore designed a user-space remote-write protocol for \sysname that implements the RDMA-style slot model of Section~\ref{sec:model-write}. On admission, the receiver reserves a slot and sends its descriptor to the source. Each subsequent grant specifies how many bytes the source may send for that write within a transmission window. The source addresses each segment to an offset in the reserved slot. The receiver accepts a segment only if its key, version, and byte range match a reserved or active slot.

\begin{figure}[t]
    \centering
    \includegraphics[width=\columnwidth]{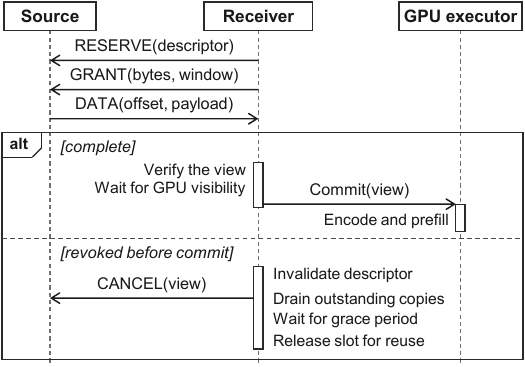}
    \caption{Message sequence for  WiFetch remote write.}
    \label{fig:write-sequence}
\end{figure}

Figure~\ref{fig:write-sequence} shows when the receiver commits a view and when it can reclaim a slot after revocation. Once all segments are in place, the receiver verifies the assembled view and waits until the data from the asynchronous copy are visible to the GPU. It then signals a single commit to the executor, even if the view arrived over several grants. If the scheduler revokes an unfinished write, the receiver stops issuing grants and invalidates the descriptor. It can reuse the slot with a fresh version once outstanding copies have drained and grace period for in-flight segments has elapsed.

\noindent\textbf{Commit-Driven Progressive Inference.}
Views for the same task can commit at different times. If the executor waits for the last view before starting inference, GPU processing of the earlier views cannot overlap with transmission of the later ones. We therefore use each commit to trigger vision encoding and incremental prefill for that task. For the first view, the executor prefills the chat preamble, source label, and image tokens to initialize the task's key-value cache. Each later view extends the same cache in commit order. When the scheduler ends acquisition, the executor appends the question and generates the answer. On a shared GPU, the executor prioritizes ready answers and orders competing view stages by the stage deadlines in Section~\ref{sec:sol-staged}, reserving time for tasks that can already answer on time~\cite{agrawal2024sarathi}. It reports stage and answer completions so the scheduler can update the remaining work and release raw views and retained inference state as they are no longer needed.

\noindent\textbf{Online Scheduler Integration.}
When several tasks offer candidate bundles, Algorithm~\ref{alg:sched} runs a separate joint simulation for each candidate that passes the airtime and memory checks. With $n$ such candidates, the scheduler samples the outstanding writes alongside each candidate on $R$ paths of up to $H$ slots, adding up to $nRH$ simulated slots before it can update grants. To reduce this decision time, the deployed scheduler uses \emph{index-only admission}. It estimates each bundle's stand-alone gain in~\eqref{eq:gain-bundle} from predicted answer accuracy, link service, and executor progress, then ranks the bundles by~\eqref{eq:index}. In that order, it admits a bundle with positive stand-alone gain if the airtime demand test passes and sufficient memory is available. The scheduler still reviews outstanding writes under contention, revokes those with low predicted commit probability, and issues grants in SEDF-SAF order. Section~\ref{sec:eval} shows that index-only admission substantially reduces scheduling time while achieving WTU close to that of the full policy.

\addtolength{\textfloatsep}{-3pt}
\addtolength{\dbltextfloatsep}{-3pt}
\section{Evaluation}
\label{sec:eval}
We evaluate \sysname in simulation and on a wireless edge testbed. We measure the utility of timely, correct answers as tasks compete for uplink airtime and GPU memory. Mechanism experiments and ablations identify which parts of the scheduler account for the gains. Finally, we deploy \sysname with live inference on a controlled uplink and on a shared Wi-Fi link to evaluate the protocol and measure the application gains on real devices.

\subsection{Experimental Setup}
\label{sec:eval-method}
\textbf{Tasks.} We use four-option questions from AirCopBench~\cite{zha2026aircopbench} to model drones uploading images of a common scene to an edge server. The tasks include questions about a particular camera among two to six drones and scene comparisons that use images from two real cameras. After removing duplicate questions and conflicting labels, we split 13,732 questions by scene group into training, validation and test sets in a 70:15:15 ratio. We draw camera-specific tasks from 601 test questions and comparisons from 83 two-camera questions. To estimate the utility of a subset of views, we use validation accuracy for the task type, source, subset size and presence of the designated camera. For comparisons, we fit the estimate with the current question held out. The simulator scores the selected subset on that question across four rotations of the answer options.

\textbf{Workloads.} The application workload combines these questions into three priority classes. Urgent object-grounding and image-quality questions carry weight 2 and have a 1s deadline. Scene comparisons and background questions carry unit weight, with 2s for comparisons and 4s for scene description or image usability. Two additional workloads isolate the effects of scheduling multi-view tasks. The \emph{all-real} workload mixes camera-specific questions and two-camera comparisons in a 2:1 ratio. The \emph{mixed} workload replaces the comparisons with counting tasks drawn from 150 synthetic scenes, each requiring two or three views. For these mechanism experiments, the default deadline allows twice the nominal time to deliver and process the candidate views and generate the answer.

\textbf{Wireless service.} Twelve sources share the simulated uplink. Each source draws a nominal rate log-uniformly between 1 and 10~Mbit/s. Independent Markov channels vary the instantaneous rates by factors of 0.4, 1.0 and 1.6. Tasks arrive as a Poisson process. To vary contention across experiments, we specify the offered wireless load $\rho_{\mathrm w}$ as the arrival rate times the mean airtime of the required views per arriving task.

\textbf{Inference.} We calibrate the simulator using Qwen3-VL-8B with 4-bit NormalFloat quantization on an NVIDIA RTX 5070 Ti Laptop GPU with 12~GB of memory and an AMD Ryzen 9 9955HX host CPU. Each $448\times448$ image contributes 196 tokens. Encoding and incremental prefill take 203.68~ms per view, averaged over the medians at six commit positions, and median answer generation takes 121.38~ms. We charge 29~MB of retained inference state per processed view. In the application simulation, each task has its own compute pipeline so we can vary contention for the two shared resources, uplink airtime and task memory.

\textbf{Baselines.} At the write level, STORM-style scheduling prioritizes by bytes~\cite{wu2026storm}. Per-write earliest-deadline-first (EDF) scheduling uses the final task deadline~\cite{horn1974}. We apply the shortest remaining processing time (SRPT) rule to airtime. This policy, airtime-SRPT, serves the write with the least remaining airtime~\cite{schrage1968srpt}. Progressive bundle-SRPT groups views by task and serves the shortest remaining bundle, using the same stand-alone view selector and progressive executor as \sysname. SEDF-SAF orders writes by stage deadline and breaks ties by airtime. We also consider two value-aware policies. Smith-ordered bundle-SRPT ranks bundles by estimated weighted answer utility per unit airtime~\cite{smith1956optimizers}. Value-aware SEDF-SAF admits higher-value tasks first and sheds the lowest-value admitted task when stage deadlines become infeasible.

We evaluate DCA and WTU over all arrivals as defined in Section~\ref{sec:model-obj}. Schedulers see the same tasks and channel traces for each seed. At each load, we average 80 runs of 40 tasks for the application and 60 runs for the all-real and mixed workload sweeps. Error bars on the load curves give 95\% confidence intervals for the means.

\subsection{End-to-End Application Performance}
\label{sec:eval-e2e}
\label{sec:eval-results}
\begin{figure*}[t]
    \centering
    \includegraphics[width=\textwidth]{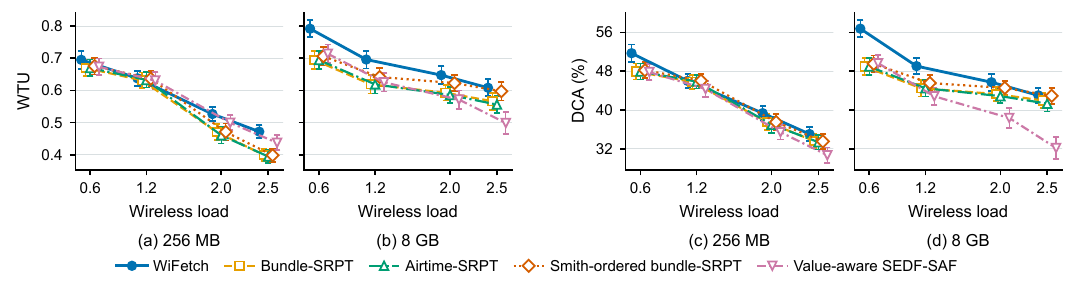}
    \caption{Application performance versus offered wireless load.   (a) and (b) show WTU with 256~MB and 8~GB of task memory, respectively.   (c) and (d) show DCA under the same budgets.}
    \label{fig:e2e}
\end{figure*}

We set $\rho_{\mathrm w}$ to 0.6, 1.2, 2.0 and 2.5 to range from spare airtime to demand well above uplink capacity. To distinguish airtime contention from competition for memory, we run the same arrivals with a 256~MB or an 8~GB task memory pool. At 29~MB of retained state per view, 256~MB holds at most eight processed views before accounting for incoming images. Concurrent multi-view tasks can thus compete for slots. The 8~GB pool accommodates the reservations in this workload. We compare \sysname with airtime-SRPT and progressive bundle-SRPT to distinguish write and bundle ordering. Smith ordering and value-aware SEDF-SAF extend this comparison to policies that incorporate task value in ordering or admission.

Figure~\ref{fig:e2e} shows that \sysname achieves the highest WTU at all four loads under both budgets. With 8~GB, where the link is the shared bottleneck, \sysname already improves on Smith ordering at load 1.2, from 0.642 to 0.696 WTU. With 256~MB the methods deliver similar utility at that load. As more tasks compete for the smaller pool, the choice of which bundles occupy it matters more. At load 2.5, \sysname delivers 0.472 WTU, compared with 0.437 for value-aware SEDF-SAF and 0.399 for progressive bundle-SRPT.

\begin{figure}[t]
    \centering
    \includegraphics[width=\columnwidth]{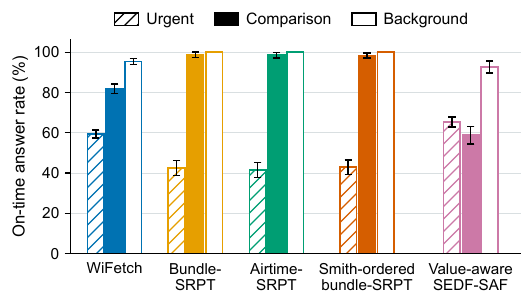}
    \caption{On-time answer rate by application class at load 2.0 with 256~MB.}
    \label{fig:classes}
\end{figure}

To see which tasks benefit when slots are scarce, we break down on-time answers by class at load 2.0 in Fig.~\ref{fig:classes}. Bundle-SRPT finishes nearly every comparison but serves only 42.5\% of urgent requests within one second. \sysname raises the urgent on-time rate to 59.4\% and still answers 81.8\% of comparisons by their deadline. Value-aware SEDF-SAF gives more service to urgent requests but finishes only 58.8\% of comparisons on time. Choosing a bundle by its expected contribution lets \sysname give urgent tasks more service while keeping most comparisons within deadline.

\begin{figure*}[t]
    \centering
    \includegraphics[width=\textwidth]{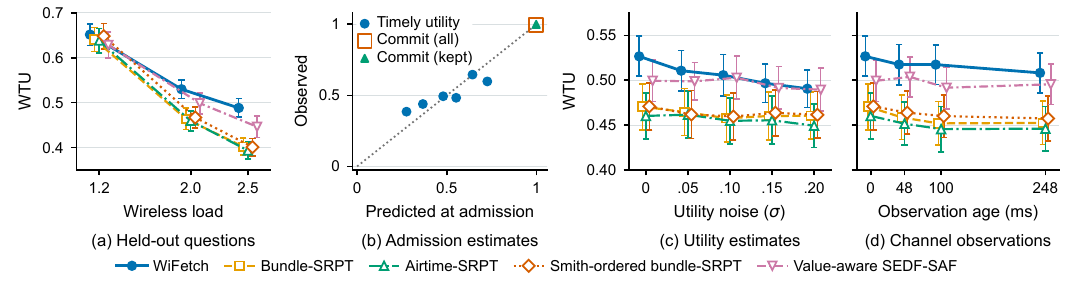}\par
        \caption{Application performance with imperfect information.   (a) uses held-out comparison questions.   (b) compares predictions at admission with observed outcomes.   (c) and (d) vary utility noise and channel observation age, respectively.}
    \label{fig:heldout-sensitivity}
\end{figure*}

{In practice, \sysname may misjudge the value of a view for a new question, and the channel may change between observation and transmission. To test whether the gains in Fig.~\ref{fig:e2e}(a) extend to unseen comparison questions, we fit view utilities once on the 71 comparison questions in the training and validation sets. We repeat the application experiment with 256~MB, drawing all comparison tasks from the remaining 12 test questions. Figure~\ref{fig:heldout-sensitivity}(a) shows similar WTU across the five schedulers at load 1.2. At loads 2.0 and 2.5, \sysname improves mean WTU over the strongest baseline, value-aware SEDF-SAF, by 6.3\% and 9.4\%, respectively.\par}

{To isolate the effects of utility errors and delayed channel observations, we vary each separately on the workload in Fig.~\ref{fig:e2e}(a) at load 2.0. Of the writes that \sysname admits, 99.4\% commit, close to the predicted 99.6\%. In Fig.~\ref{fig:heldout-sensitivity}(b), \sysname underestimates timely utility at the low end of the prediction range and overestimates it at the high end. We add independent zero-mean Gaussian noise to the estimated accuracy of each view subset and clip the estimates to $[0,1]$ without changing the answers. Figure~\ref{fig:heldout-sensitivity}(c) shows that as the noise standard deviation $\sigma$ rises from 0 to 0.20, \sysname's mean WTU falls from 0.527 to 0.491, close to the 0.489 of value-aware SEDF-SAF. Channel observation delays have a smaller effect over the range in Fig.~\ref{fig:heldout-sensitivity}(d). With a 248~ms delay and the same service traces, \sysname achieves 0.508 WTU, compared with 0.495 for value-aware SEDF-SAF.\par}

\begin{figure*}[t]
    \centering
    \includegraphics[width=\textwidth]{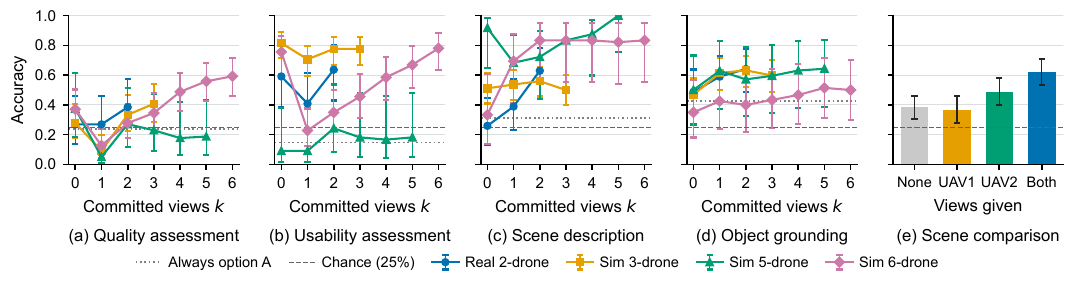}
    \caption{Answer accuracy by view subset.   (a)--(d) vary the number of views for four camera-specific tasks.   (e) varies which cameras supply a two-view scene comparison.}
    \label{fig:e0}
\end{figure*}

\subsection{Scheduling Mechanisms}
\label{sec:eval-mechanisms}
Section~\ref{sec:eval-e2e} shows that \sysname delivers more timely answer utility than ordering writes or bundles by service time or task value. To identify where this gain comes from, we examine the decisions developed in Section~\ref{sec:solution}. We first isolate the value of acquiring views together and delivering them in time for progressive inference. We then test when an additional view justifies its cost, which bundles benefit from selective admission, and how the executor and scheduler implement these decisions under contention.

\begin{figure}[t]
    \centering
    \includegraphics[width=\columnwidth]{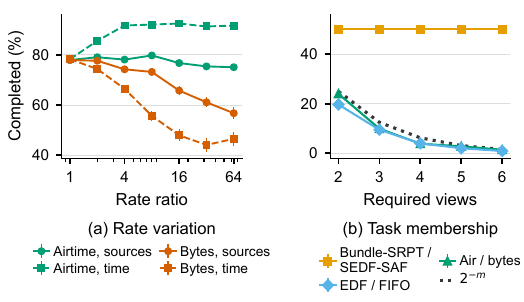}
    \caption{On-time task completion as (a) link rates vary across sources or over time and (b) the number of views required per task increases.}
    \label{fig:membership}
\end{figure}

\textbf{Accuracy gains from task-relevant views.} We vary the subset of images supplied to the model and score its answers to the same questions. Figure~\ref{fig:e0} shows why the identity and combination of views matter. For an image-quality question naming one of six cameras, a randomly selected view gives 12.7\% accuracy, whereas the full set, which includes the named camera, gives 59.3\%. For two-camera scene comparisons, even the better single-camera choice gives only 48.8\% accuracy. Supplying both views raises it to 62.4\%. These measurements motivate the joint view utility in Section~\ref{sec:sol-insuff}.

\begin{figure}[t]
    \centering
    \includegraphics[width=\columnwidth]{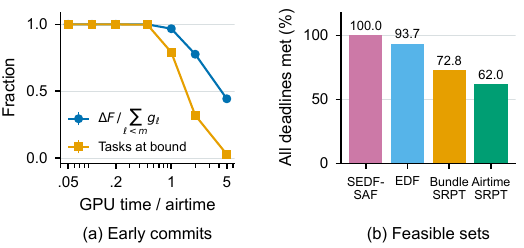}
    \caption{Progressive inference.   (a) measures latency savings from early commits.   (b) compares the scheduling rules on feasible task sets.}
    \label{fig:stages}
\end{figure}

\textbf{Completion gains from airtime ordering and task grouping.} Delivering a useful subset requires knowing both its airtime and which writes belong together. We isolate airtime by varying rates across sources or over time for single-view tasks. Figure~\ref{fig:membership}(a) shows that at a 16:1 temporal rate ratio, airtime ordering completes 92.5\% of tasks on time, compared with 47.9\% for byte ordering. This is the service-time effect identified in Proposition~\ref{prop:byte-priority}. We then hold link rates equal and constant and increase the number of jointly required views. In Fig.~\ref{fig:membership}(b), progressive bundle-SRPT and SEDF-SAF keep each task's writes together and complete half the tasks throughout the sweep. The completion fraction for individual-write priorities falls towards $2^{-m}$ as the required view count $m$ grows. This reproduces the loss from ignoring task membership in the instances of Theorem~\ref{thm:insufficiency}.

\textbf{Latency reduction through early view commits.} For the same commit sequence, we run inference from the first commit or wait for the last, and vary processing time relative to airtime. Figure~\ref{fig:stages}(a) shows how much of the latency saving in Corollary~\ref{cor:overlap} early execution realizes. When per-view processing time is at most half the mean view airtime, at least 99.75\% of tasks attain the full saving. The GPU can finish the earlier views while later ones are still in transit.

This overlap makes the order of intermediate commits consequential even when the final task deadlines are fixed. We therefore fix the admitted views, use constant-rate links and independent compute pipelines, and enumerate schedules to determine which of 400 small instances are feasible. SEDF-SAF agrees with exhaustive search on all 400. Figure~\ref{fig:stages}(b) compares the rules on the feasible subset. Scheduling to intermediate stage deadlines serves every such instance, whereas per-write EDF meets all deadlines on 93.7\%. The comparison confirms the feasibility prediction of Theorem~\ref{thm:staged} under its stated assumptions.

\begin{figure*}[t]
    \centering
    \includegraphics[width=\textwidth]{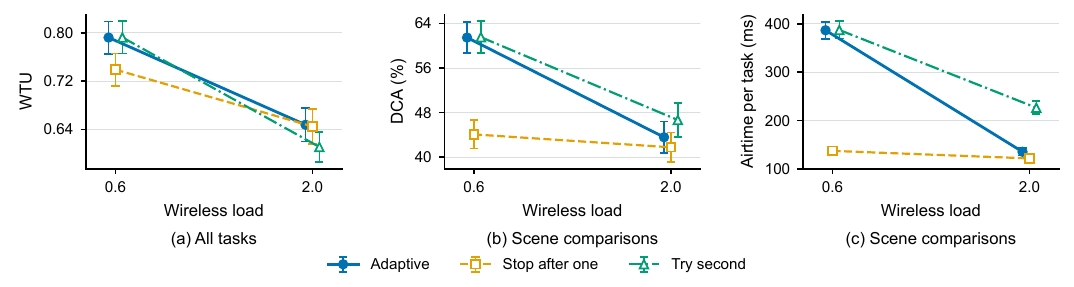}
    \caption{Stopping after one comparison view. (a)--(c) show application WTU, comparison DCA and airtime per arriving comparison for three continuation rules.}
    \label{fig:stopping}
\end{figure*}

\begingroup
\clubpenalty=10000
\textbf{Utility gains from adaptive stopping under contention.} Section~\ref{sec:sol-stoch} uses prices to turn a joint scheduling problem into per-task decisions. To measure the utility retained by this decomposition, we choose instances small enough to solve the joint problem with advance knowledge of the channel trace. For each of four task and view configurations, we compare this offline optimum with the exact priced per-task policy of Theorem~\ref{thm:lagrange} and the online \sysname scheduler over 100 instances. Memory is nonbinding, so we set $\mu=0$ and search over the airtime price $\lambda$ for the dual bound. Table~\ref{tab:optimum} shows that the priced policy obtains 78.4--90.4\% of offline utility across configurations, and \sysname obtains 70.3--85.0\%. The per-task airtime price thus retains much of the joint scheduling benefit on these instances.
\par\endgroup
\begin{table}[t]
\centering
\caption{Utility of online policies relative to the offline optimum and the dual bound $\mathcal L^\star$ for $K$ tasks with $m$ views each.}
\label{tab:optimum}
\footnotesize
\begin{tabularx}{\columnwidth}{@{}Xrrr@{}}
\toprule
$K$ / $m$ / views & \multicolumn{2}{c}{Fraction of offline optimum} & \sysname / $\mathcal L^\star$\\
 & \sysname & Exact priced & \\
\midrule
4 / 2 / optional & 0.818 & 0.871 & 0.794\\
4 / 2 / fixed & 0.703 & 0.784 & 0.610\\
3 / 3 / optional & 0.850 & 0.904 & 0.831\\
3 / 3 / fixed & 0.733 & 0.801 & 0.637\\
\bottomrule
\end{tabularx}
\end{table}

\begin{figure*}[t]
    \centering
    \includegraphics[width=\textwidth]{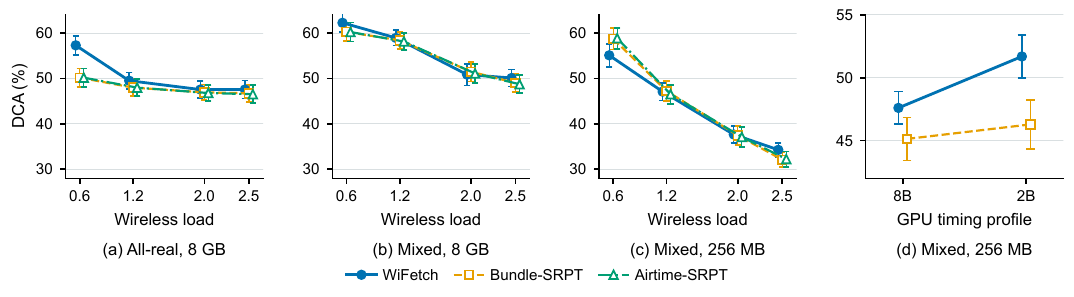}
    \caption{Selective admission.   (a) compares schedulers with common view information.   (b) and (c) vary load under two memory budgets.   (d) varies inference speed at load 2.0.}
    \label{fig:regimes}
\end{figure*}

To test when a second view is worth its airtime, we keep initial admission fixed on the 8~GB application workload and change only the decision after the first comparison image commits. The scheduler either answers immediately, tries the second view whenever feasible, or uses the \sysname stopping rule. Figure~\ref{fig:stopping} shows that at load 0.6, adaptive stopping matches the WTU of trying the second view and returns timely two-view answers for 92.9\% of comparison arrivals. At load 2.0, always trying a feasible second view still improves DCA on comparisons, but spends 227~ms of airtime per arriving comparison. Adaptive stopping uses 135~ms and raises application WTU from 0.611 to 0.648. These results support charging the marginal gain in~\eqref{eq:one-step-gain} for airtime. A second view can improve one answer yet reduce total utility by delaying other tasks.

\textbf{Selective admission gains under load and memory pressure.} To test whether the bundle selection and admission rule of Section~\ref{sec:sol-sched} adds value when the baselines know which views are useful, we give all three schedulers the same learned view information on the all-real workload. Figure~\ref{fig:regimes}(a) shows that \sysname reaches 57.3\% DCA at load 0.6, compared with 50.2\% for either airtime-SRPT or progressive bundle-SRPT. At the two highest loads the three are close. To separate the effect of memory, we next run the same mixed arrivals under both budgets, charging 29~MB per view. Figures~\ref{fig:regimes}(b) and~\ref{fig:regimes}(c) show similar DCA for \sysname and bundle-SRPT at load 2.5 with 8~GB. With 256~MB, short bundles do well at light load, but at load 2.5 selective admission raises DCA from 32.1\% to 34.3\%. At that load, occupying a scarce slot also determines which waiting tasks can still obtain their required views.

A faster edge GPU can process more of the views admitted before their deadlines. To examine whether \sysname can exploit that capacity with the same 256~MB pool, we emulate faster service using the measured Qwen3-VL-2B timings of 64.95~ms per view and 55.56~ms per answer. Both profiles use the 8B answer utilities and charge 22~MB per view, with deadlines scaled to the corresponding service times. Figure~\ref{fig:regimes}(d) shows that at load 2.0, faster processing raises \sysname DCA from 47.6\% to 51.7\%, compared with a rise from 45.1\% to 46.3\% for bundle-SRPT. Selecting bundles by their expected timely contribution makes better use of the additional processing capacity.

\begin{figure}[t]
    \centering
    \includegraphics[width=\columnwidth]{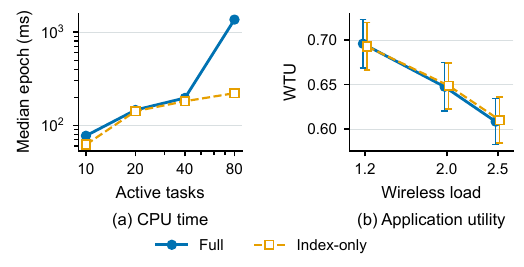}
    \caption{Full and index-only admission.   (a) measures scheduler time as the active task count grows.   (b) compares application WTU with 8~GB.}
    \label{fig:decision}
\end{figure}

\begin{table}[t]
\centering
\caption{Change in DCA relative to full \sysname on the mixed workload with 8~GB of task memory.}
\label{tab:e5}
\footnotesize
\begin{tabularx}{\columnwidth}{@{}Xrr@{}}
\toprule
Change to full \sysname & Load 1.2 & Load 2.0\\
\midrule
Freeze the channel forecast & $-0.036$ & $-0.070$\\
Disable reevaluation of admitted writes & $-0.017$ & $-0.058$\\
Use batch delivery deadlines & $-0.005$ & $-0.008$\\
Use deadlines for the full view set & $-0.013$ & $-0.020$\\
\bottomrule
\end{tabularx}
\end{table}

\textbf{Lower scheduling overhead with index-only admission.} The scheduler also has to decide which bundle to admit before the next grant. The full policy samples joint channel paths as it tests competing bundles. To assess the cost of this step, we time a scheduling epoch on one CPU thread as the active task count grows, then compare application WTU with full and index-only admission. Figure~\ref{fig:decision}(a) shows that at 80 active tasks, omitting the repeated joint simulations reduces median scheduling time from 1.36~s to 221~ms. Figure~\ref{fig:decision}(b) shows that the two policies deliver similar WTU across the three tested loads, including 0.648 and 0.649 at load 2.0. We therefore use index-only admission in the deployments.

{\interlinepenalty=10000
We further examine the contribution of individual scheduling components by varying one component at a time. Table~\ref{tab:e5} reports the resulting changes in DCA on the mixed workload at loads 1.2 and 2.0.\par}

\begin{figure}[!b]
    \centering
    \includegraphics[width=\columnwidth]{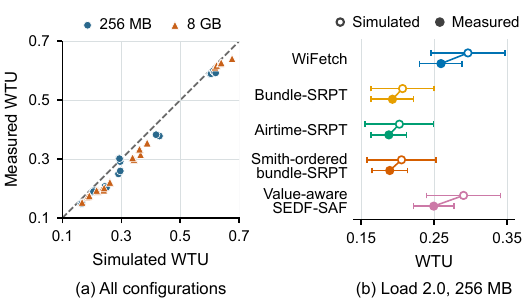}
    \caption{Controlled uplink. (a) Simulated versus measured WTU for 40 configurations. The dashed line marks equality. (b) Mean WTU and 95\% confidence intervals by scheduler.}
    \label{fig:live-sim}
\end{figure}

\begin{figure}[!b]
    \centering
    \includegraphics[width=\columnwidth]{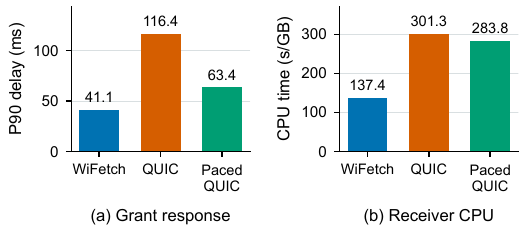}
    \caption{Common-grant replay.   (a) and (b) compare grant-to-first-byte delay and receive-path CPU cost.}
    \label{fig:transport}
\end{figure}

\begin{figure*}[!t]
    \begin{minipage}[t]{\columnwidth}
        \centering
        \includegraphics[width=\columnwidth]{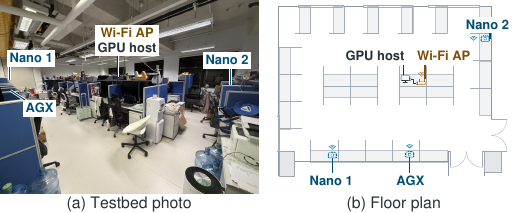}
        \caption{Three-device Wi-Fi testbed.   (a) shows the deployment and   (b) the device locations.}
        \label{fig:testbed}
    \end{minipage}\hfill
    \begin{minipage}[t]{\columnwidth}
        \centering
        \includegraphics[width=\columnwidth]{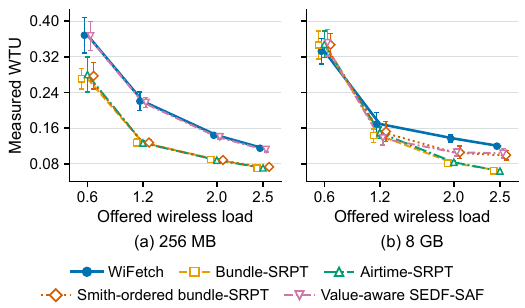}
        \caption{Application WTU on the shared Wi-Fi link with 256~MB and 8~GB of task memory.}
        \label{fig:ota}
    \end{minipage}
\end{figure*}

\begin{figure*}[!b]
    \centering
    \includegraphics[width=\textwidth]{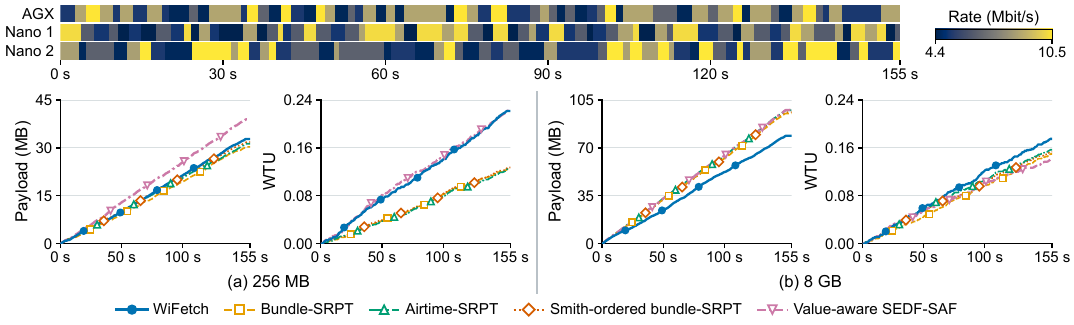}
    \caption{A paired Wi-Fi run at load 1.2. Both memory budgets share the three devices' calibrated uplink rate schedules (top).   (a) and (b) show cumulative distinct payload and WTU. The payload axes use different scales.}
    \label{fig:timeline}
\end{figure*}

\subsection{Controlled Execution with Live Inference}
\label{sec:eval-sys}
To test whether \sysname delivers application gains when a real GPU generates the answers, and whether the simulation captures those gains, we run the application on a controlled uplink. Twelve logical sources send JPEG images through the \sysname protocol to a receiver sharing one GPU across tasks. Each committed view triggers incremental prefill, and ending acquisition triggers answer generation. For each scheduler, load and memory budget, we run five paired 150-second trials. We replay the same questions, arrivals and channel schedules in simulation using the deployed index-only admission rule, one shared GPU and the per-view and answer times measured in the corresponding trial. For a fair comparison, we enable answer reservation for all schedulers in both the live trials and the matched simulations.

Figure~\ref{fig:live-sim}(a) compares mean WTU for each configuration. The mean absolute difference between prediction and measurement is 0.025 WTU. Figure~\ref{fig:live-sim}(b) examines the scheduling comparison where both memory and airtime are scarce. At load 2.0 with 256~MB, the simulator predicts 0.296 WTU for \sysname and 0.207 for progressive bundle-SRPT. The receiver achieves 0.259 and 0.193, respectively, with live answers. Both experiments place \sysname close to value-aware SEDF-SAF and above the three service-ordering baselines. The matched runs reproduce this scheduling advantage despite the difference in absolute WTU.

\textbf{WiFetch protocol.} With index-only admission, the median scheduling time per epoch is 6.2~ms in the live trials, and the 95th percentile is 23.5~ms. To isolate the cost of executing a grant from that of scheduling, we replay the same grant sequence on loopback using the \sysname protocol, QUIC~\cite{rfc9000}, and QUIC paced by the grants. Figure~\ref{fig:transport} shows that pacing reduces the \mbox{90th-percentile} grant-to-first-byte delay from 116.4 to 63.4~ms. The \sysname protocol starts delivery sooner, at 41.1~ms, and uses 137.4~s of receive-path CPU time per GB compared with 283.8~s/GB for grant-paced QUIC.

\subsection{Over-the-Air Deployment on Three Devices}
\label{sec:eval-ota}

To determine whether these gains carry over to devices contending on a physical Wi-Fi link, we deploy \sysname in room CB806A at the University of Hong Kong. Figure~\ref{fig:testbed} shows the three image sources, one Jetson AGX and two Jetson Nanos, sharing an AP connected by Ethernet to the GPU host. To impose repeatable channel variation, we configure each device's Realtek RTL8822CE driver for a 20~MHz transmit channel and independently draw one of five physical-layer settings with equal probability. The choices are orthogonal frequency-division multiplexing at 6, 9 or 12~Mbit/s and single-stream very high throughput at modulation and coding scheme index 0 or 1. Each device holds its setting for a duration drawn uniformly between one and three seconds before drawing again. Across five paired 150-second runs per configuration, the schedulers receive the same arrivals and target rate schedules while the radios contend and retransmit over the air.

With 256~MB, \sysname delivers higher mean WTU than progressive bundle-SRPT at all four loads in Fig.~\ref{fig:ota}. At load 1.2 the relative gain is 72.9\%. Much of the gain comes from urgent tasks. \sysname returns a correct answer within one second for 17.3\% of urgent arrivals, compared with 0.10\% for bundle-SRPT. Value-aware SEDF-SAF also gives priority to urgent tasks and achieves comparable WTU under this budget. With 8~GB, more candidate views can occupy the receiver together, and the choice of which ones to transmit becomes more consequential. At load 2.0, \sysname achieves 0.137 WTU vs. 0.106 for value-aware SEDF-SAF.

Across the four loads and both memory budgets, \sysname achieves 4.5\% higher mean WTU than value-aware SEDF-SAF while reducing the mean distinct image payload received per run by 24.7\%, from 63.34 to 47.67~MB. Figure~\ref{fig:timeline} illustrates how selective acquisition affects both utility and payload on one matched run of 1,696 arrivals. With 256~MB, \sysname and value-aware SEDF-SAF both finish at 0.222 WTU, but \sysname uses 15.9\% less payload (32.79 versus 39.00~MB). With 8~GB on the same trace, \sysname delivers higher WTU while receiving less data. The deployment thus shows two benefits of selective acquisition on a shared wireless link. It delivers more utility when additional views can be admitted and uses less traffic for comparable utility when few views fit.

\section{Conclusion}
\label{sec:conclusion}
We presented \sysname, a progressive wireless data access framework for interactive edge AI. As an edge model processes the inputs already available, \sysname uses the progress of each task to decide which inputs to fetch next and when they must arrive to contribute to a timely answer. It evaluates complementary inputs together and weighs their expected benefit against the airtime and memory they would occupy. When the available inputs are sufficient, the server can proceed with the answer and give other tasks access to those resources.

In end-to-end simulations, \sysname achieved higher mean weighted utility of timely correct answers than the evaluated baselines across the tested loads and memory budgets. Under contention, an additional view could improve the answer to one request while delaying others past their deadlines. \sysname improved overall utility by accounting for this tradeoff when deciding whether to continue acquisition. We implemented a receiver-authorized protocol for existing network stacks and deployed \sysname on a controlled uplink and a three-device Wi-Fi testbed. On the Wi-Fi testbed, \sysname improved mean weighted utility while reducing the distinct image payload the server received.
In future work, we will study how source mobility, information freshness, and data reuse across tasks affect progressive wireless data access for interactive AI.

\IEEEtriggeratref{14}
\bibliographystyle{IEEEtran}
\bibliography{refs}

\end{document}